\documentclass[conference,9pt]{IEEEtran}
\IEEEoverridecommandlockouts

\usepackage{cite}
\usepackage{amsmath,amssymb,amsfonts}
\usepackage{graphicx}
\usepackage{textcomp}
\usepackage{xcolor}
\usepackage{xspace}
\usepackage{booktabs}
\usepackage{algorithm}
\usepackage[noend]{algpseudocode}

\usepackage{multirow}
\usepackage{array}
\usepackage{microtype}
\usepackage[hyphens]{url}
\usepackage[colorlinks=true,linkcolor=blue!55!black,citecolor=blue!55!black,
            urlcolor=blue!55!black,pdfusetitle=false]{hyperref}

\ifdefined\pdfsuppressptexinfo \pdfsuppressptexinfo=-1 \fi
\ifdefined\pdfinfoomitdate \pdfinfoomitdate=1 \fi
\hypersetup{pdfauthor={Arghadip Das, Arnab Raha, Shamik Kundu, Amit Agarwal, Mark Anders, Deepak Mathaikutty, Vijay Raghunathan},pdfsubject={},pdfkeywords={},pdfcreator={},pdfproducer={},
  pdftitle={Scale as You Need: An Energy-Efficient NPU with Runtime-Scalable
            Quality Across the Full Datapath}}

\makeatletter
\def\section{\@startsection{section}{1}{\z@}{0.8ex plus 0.3ex minus 0.2ex}%
{0.4ex plus 0.2ex minus 0ex}{\normalfont\normalsize\centering\scshape}}
\def\subsection{\@startsection{subsection}{2}{\z@}{0.7ex plus 0.3ex minus 0.2ex}%
{0.3ex plus 0.2ex minus 0ex}{\normalfont\normalsize\itshape}}
\def\@IEEENORMtitlevspace{0.5\baselineskip}
\def\@IEEEMINtitlevspace{0.25\baselineskip}
\makeatother

\newcommand{\qpu}{QuNPU\xspace}
\newcommand{\qtune}{QTune\xspace}
\newcommand{\dq}{\Delta q}              %
\newcommand{\dqp}{\widehat{\Delta q}}   %
\newcommand{\dqu}{\smash{\Delta q^{+}}} %
\newcommand{\setP}{\mathcal{P}}         %
\newcommand{\setS}{\mathcal{S}}         %
\newcommand{\setT}{\mathcal{T}}         %
\newcommand{\wa}[2]{W#1A#2\xspace}      %
\newcommand{\ExMy}[2]{E#1M#2}           %
\definecolor{ktrunc}{HTML}{BF6410}
\definecolor{kscale}{HTML}{9C7A00}
\definecolor{kformat}{HTML}{B53537}
\definecolor{kcodec}{HTML}{74472E}
\makeatletter
\newcommand{\val}[1]{\@ifundefined{qv@#1}{\textbf{[#1]}}{\@nameuse{qv@#1}}}
\newcommand{\setval}[2]{\expandafter\gdef\csname qv@#1\endcsname{#2}}
\makeatother
\setval{att.overhead.max}{1.5}
\setval{att.overhead.min}{1.2}
\setval{cal.llm.windows}{256}
\setval{cal.rn50.images}{10,000}
\setval{cert.cv.images}{30,000}
\setval{cert.gemma.windows}{752}
\setval{cert.qpu.n}{20}
\setval{cert.qpu.other}{eight}
\setval{cert.qpu.sel}{12}
\setval{cert.w8a8.windows}{732}
\setval{chip.own.eq}{one}
\setval{chip.own.more}{14}
\setval{chip.own.n}{20}
\setval{cross.n}{9}
\setval{cross.over}{6}
\setval{cross.worst}{80.2}
\setval{em.act}{0.4}
\setval{floor.max.qpu.red}{8.0}
\setval{floor.min.qpu.red}{1.1}
\setval{gain.max.mac.all}{26}
\setval{gain.min.mac.all}{4.3}
\setval{grid.gain.max}{7.1}
\setval{hol.gain.max}{14.4}
\setval{hol.gain.min}{4.6}
\setval{hw.area.all.pct}{3.8}
\setval{hw.gate.cells}{650}
\setval{hw.mac.cols}{32}
\setval{hw.mac.weights}{4,096}
\setval{hw.mem.mib}{2}
\setval{mc.c.m6.gemma}{3.37}
\setval{mod.loadstore.max}{40}
\setval{mod.loadstore.min}{20}
\setval{mod.mac.max}{45}
\setval{mod.mac.min}{34}
\setval{o2.max}{52.8}
\setval{o2.median}{0.33}
\setval{o3.ls.off}{11.9}
\setval{o3.ls.on}{0.48}
\setval{permodel.below.n}{10}
\setval{permodel.n}{20}
\setval{prof.llm.windows}{256}
\setval{qt.meas.max}{193}
\setval{qt.meas.min}{144}
\setval{qt.passes}{four}
\setval{qt.space.exp}{559}
\setval{qt.space.gemma.exp}{1431}
\setval{qt.space.rn50.exp}{244}
\setval{qt.space.vit.exp}{254}
\setval{qt.space.w4a16.exp}{388}
\setval{qt.space.w8a8.exp}{559}
\setval{qta.n}{20}
\setval{qta.noint.lo}{12}
\setval{qta.single.lo}{10}
\setval{qta.uniform.lo}{10}
\setval{rob.cases}{20}
\setval{rob.chip.n}{20}
\setval{rob.chip.over}{8}
\setval{rob.qpu.over}{7}
\setval{routed.delta.abs}{3.5}
\setval{save.max.qpu.0.5}{34.6}
\setval{save.max.qpu.1}{35.2}
\setval{save.max.qpu.chip1}{31.1}
\setval{save.min.qpu.0.5}{5.3}
\setval{save.min.qpu.1}{6.3}
\setval{save.min.qpu.chip1}{5.3}
\setval{save.w4a16.bfp8.1}{33.2}
\setval{static.pairs}{16}
\setval{static.wins}{13}
\setval{wl.fp32.ppl}{16.48}
\setval{wl.gemma.fp32}{13.93}
\setval{wl.gemma.layers}{276}
\setval{wl.gemma.ppl}{14.38}
\setval{wl.llama.layers}{112}
\setval{wl.rn50.fp32}{80.84}
\setval{wl.rn50.layers}{54}
\setval{wl.rn50.top1}{80.37}
\setval{wl.vit.fp32}{81.07}
\setval{wl.vit.layers}{50}
\setval{wl.vit.top1}{80.96}
\setval{wl.w4a16.ppl}{19.61}
\setval{wl.w8a8.ppl}{16.76}
\setval{wl.window}{256}

\begin{document}
\bstctlcite{IEEEexample:BSTcontrol}

\title{Scale as You Need: An Energy-Efficient NPU with Runtime-Scalable Quality Across the Full Datapath}

\author{
    Arghadip Das\textsuperscript{1}, Arnab Raha\textsuperscript{2}, Shamik Kundu\textsuperscript{2}, Amit Agarwal\textsuperscript{2}, Mark Anders\textsuperscript{2}, Deepak Mathaikutty\textsuperscript{2}, Vijay Raghunathan\textsuperscript{1} \\
    \small\textsuperscript{1}\textit{School of Electrical and Computer Engineering, Purdue University}, West Lafayette, IN, USA, \{das169, vr\}@purdue.edu \\
    \small\textsuperscript{2}\textit{Intel Corporation}, \{arnab.raha, shamik.kundu, amit1.agarwal, mark.a.anders, deepak.a.mathaikutty\}@intel.com
    \thanks{This work was supported in part by CoCoSys, one of the seven centers sponsored by the Semiconductor Research Corporation (SRC) and DARPA under the Joint University Microelectronics Program 2.0 (JUMP 2.0).}
    \thanks{This work has been submitted to the IEEE for possible publication. Copyright may be transferred without notice, after which this version may no longer be accessible.}
}

\maketitle

\begin{abstract}
AI model architectures and number formats are diversifying, and edge and client platforms run these models on neural processing units (NPUs).
Since battery life depends on the energy per inference, an NPU must be energy-efficient while still supporting all of these models.
Reduced precision saves energy, but models differ in the precision they tolerate, so the NPU must make its precision configurable.
Most models are dominated by multiply-accumulate (MAC) operations, so NPU designs make mainly the MAC array configurable.
However, the load and store units, scale unit, accumulator, and post-processing module are over-designed for the most demanding model.
\emph{These modules and their on-chip memory accesses consume more energy than the MAC array, and their precision also determines the output quality.}
Every module must therefore be configurable at runtime, which poses two challenges.
First, the configurability must add little area and cost little energy in the exact mode, which computes at full precision.
Second, the settings must keep the quality loss within the application's quality degradation bound.
The layers within a model also vary in error tolerance.
Per-layer settings can thus save more, but the configuration space then grows exponentially, and each configuration's loss is measurable only on the full model.
\emph{We therefore propose \qpu, a holistically designed NPU in which every module scales its precision at runtime while retaining the exact mode.}
Low-cost logic at each module input clears low-order operand bits or compresses the stored activations.
One configuration word per layer configures the setting for each module.
Activations stored with fewer bits also let the MAC array clear their unused low-order bits with almost no further loss.
We further propose \qtune, which selects the precision of every module on every layer to save the most energy within the bound. This selection uses losses measured on a calibration set and is certified statistically on a test set.
As a case study, we integrate \qpu into a client NPU in a 7~nm process design kit and evaluate it on prompt processing and image classification without retraining.
With \val{hw.area.all.pct}\% more logic area, \qpu saves \val{save.min.qpu.0.5}\% to \val{save.max.qpu.0.5}\% of the over-designed NPU's datapath energy within a 0.5\% bound and \val{save.min.qpu.1}\% to \val{save.max.qpu.1}\% within a 1\% bound.
At bounds of 0.5\% to 5\%, \qpu saves \val{gain.min.mac.all}\% to \val{gain.max.mac.all}\% more than an NPU that configures only its MAC array.

\end{abstract}

\section{Introduction}\label{sec:intro}

AI model architectures are diversifying, from convolutional neural networks~\cite{he2016resnet} to transformers~\cite{dosovitskiy2021vit,meta2024llama32} and state-space models~\cite{gu2024mamba}.
Their number formats range from 16-bit floating point to 8- and 4-bit integers~\cite{jacob2018quantization}, often with one scale factor per group of weights~\cite{dai2021vsquant,rouhani2023sharedmicro}, and new activation functions appear~\cite{ghodrati2024tandem,karami2025nongemm}.
Edge and client platforms run these models on neural processing units (NPUs)~\cite{kim2026bident,kundu2026katana}.
Since battery life depends on the energy per inference, an NPU must be energy-efficient while still supporting all of these models~\cite{raha2025llmnpu,das2026dynner,das2025xamba,das2025grannite,das2026nexus}.
Despite this diversity, most models are dominated by multiply-accumulate (MAC) operations~\cite{sze2017efficient}.
The MAC array is therefore the main NPU component~\cite{raha2021design,park2022samsungnpu,raha2026sparsedroop}, and NPU designs focus on it.
To save energy, commercial NPUs select the MAC-array precision per model~\cite{raha2025flexnpu,park2022samsungnpu}, and precision-scalable arrays~\cite{sharma2018bitfusion,lee2019unpu,ryu2019bitblade} and configurable-accuracy multipliers~\cite{mrazek2019alwann,elangovan2022axbxp} scale it further.

\begin{figure}[t]
  \centering
  \includegraphics[width=\columnwidth]{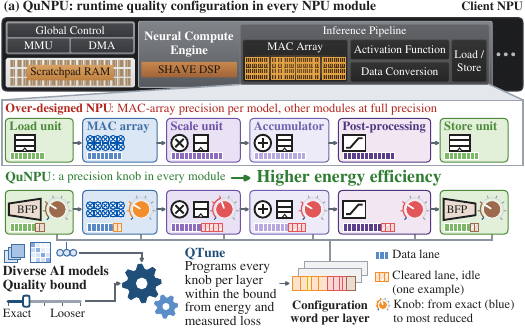}\\[4pt]
  \includegraphics[width=\columnwidth]{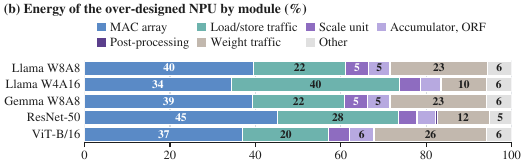}
  \caption{(a) Precision per module in a tile of a client NPU~\cite{intel2026coreultra}, over-designed and in \qpu; (b) energy of the over-designed NPU by module (W$x$A$y$: $x$-bit integer weights and $y$-bit integer activations).}
  \label{fig:energy_reach}
\end{figure}

\begin{figure*}[t]
  \centering
  \includegraphics[width=\textwidth]{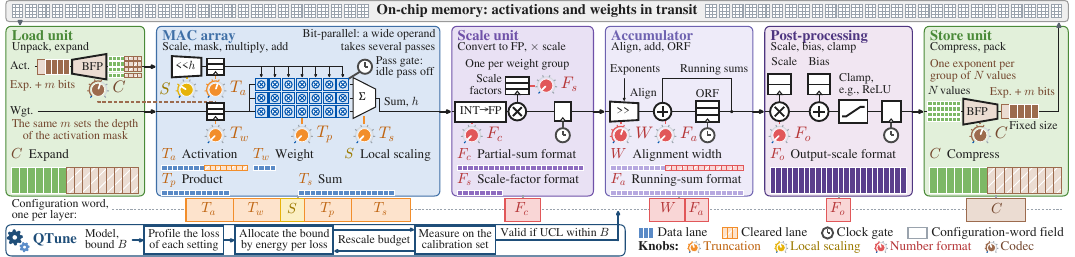}
  \caption{\qpu's modules and precision knobs, \qtune, which decides the settings, and a case-study configuration.}
  \label{fig:qpu_arch}
\end{figure*}

However, these models require more than a MAC array, so the \emph{datapath} of the NPU comprises the array, further modules, and the on-chip memory (Fig.~\ref{fig:energy_reach}a).
A load unit reads activations and weights from the on-chip memory into the MAC array.
A scale unit converts the partial sum of each weight group to floating point and scales it. An accumulator adds the scaled sums in an output register file (ORF).
A post-processing module then applies the output scale, the bias, and the activation function, and a store unit writes the results to the on-chip memory.
These modules are \emph{over-designed} for the most demanding model: they compute at the full width of each layer's datatype, in floating-point formats fixed at design time.
\emph{These modules and their on-chip memory accesses consume more energy than the MAC array, even when idle modules are clock-gated (Fig.~\ref{fig:energy_reach}b).}

A focus on the MAC array thus neglects how the other modules affect energy and quality.
By Amdahl's law, precision scaling confined to the MAC array saves at most the array's energy share.
Moreover, an over-designed module wastes energy, whereas an under-designed module degrades the quality even when the MAC array computes exactly.
A static design at reduced precision must suit the least tolerant model and layer. Such a design can neither compute exactly nor move to a more precise configuration.
\emph{Since models, layers, and modules require different precisions, an energy-efficient NPU must be designed holistically, with every module quality-configurable at runtime.}
However, prior work reduces the precision of single modules only, e.g., of partial sums~\cite{hwang2026psumquant,tan2025apsq} or stored activations~\cite{judd2016proteus,lascorz2019shapeshifter,fang2025anda}.

One could instead save energy by quantizing the model further, e.g., to \wa{4}{8}.
However, an NPU vendor receives the model trained and quantized, usually without its training data, so the vendor cannot retrain it at a lower precision~\cite{nagel2021whitepaper}.
Post-training quantization to fewer bits, e.g., to \wa{4}{4} even with rotations~\cite{ashkboos2024quarot}, changes the quality in coarse steps and without a guarantee.
\emph{The NPU must therefore save energy on the deployed model, in fine steps within its datatype, under a quality degradation bound that the application selects.}

Designing such an NPU poses two challenges.
First, every module requires a \emph{precision knob}, i.e., a runtime control of its precision. Each knob must add little area and, in the \emph{exact mode} at full precision, cost little energy and no cycles.
Second, a reduced setting saves energy but degrades the output quality relative to the exact mode. This \emph{quality loss} must remain within the quality degradation bound, hereafter the \emph{bound}.
Since layers and modules differ in sensitivity, per-layer settings can save more, but the configuration space grows exponentially with the layers.
Moreover, errors propagate across layers and knobs interact, so a configuration's loss can be measured only on the full model.
We address these challenges with the following contributions:
\begin{itemize}
  \item We propose \qpu, to our knowledge the first NPU to make the precision of every module, from the load unit to the store unit, runtime-configurable while retaining the exact mode. Three design rules keep the knobs low-cost. Exact settings leave modules unchanged. Reduced settings save energy by clearing low-order bits or compressing activations. One configuration word per layer configures the setting for each module.
  \item \qpu couples the activation compression in the load and store units with the MAC array. The store unit keeps each group of activations in block floating point (BFP), i.e., one shared exponent and a few mantissa bits per value. The MAC array shifts the restored values of a group so that the stored bits occupy the most significant positions. Clearing the remaining low-order bits, which are zero in nearly every group, causes almost no further loss, and all-zero multiplier passes are clock-gated.
  \item We further propose \qtune, which selects the knob settings for a given model and bound. \qtune predicts the loss of a configuration from a profile that separates the loss of each knob setting from each layer's share in it. \qtune then spends the bound on the settings that save the most energy per unit of predicted loss. Full-model measurements on a calibration set correct the prediction, and the selection is certified on a test set.
  \item As a case study, we integrate \qpu into a client NPU and evaluate it on language and vision models. With \val{hw.area.all.pct}\% more logic area, \qpu saves \val{save.min.qpu.0.5}\% to \val{save.max.qpu.0.5}\% of the over-designed NPU's datapath energy within a 0.5\% bound and \val{save.min.qpu.1}\% to \val{save.max.qpu.1}\% within a 1\% bound. At bounds of 0.5\% to 5\%, \qpu saves \val{gain.min.mac.all}\% to \val{gain.max.mac.all}\% more than an NPU that configures only its MAC array. Unlike a static chip, \qpu can move to a validated tighter configuration if the model or its inputs change.
\end{itemize}

\section{Background and Motivation}\label{sec:background}

\begin{figure*}[t]
  \centering
  \includegraphics[width=\textwidth]{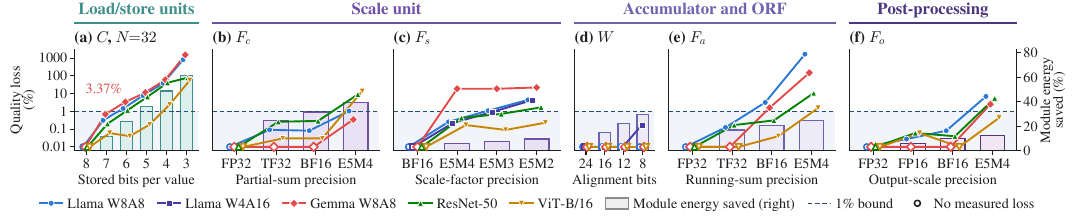}
  \caption{Precision of each module beyond the MAC array, set alone on every layer: quality loss per workload and module energy saved on Llama \wa{8}{8}.}
  \label{fig:choices}
\end{figure*}

\subsection{NPU Modules and Terminology}\label{sec:datapath}

Fig.~\ref{fig:qpu_arch} details the datapath of Section~\ref{sec:intro}.
The MAC array multiplies integer activations and weights and sums the products of each weight group in registered adder trees ($\Sigma$).
The resulting partial sums pass through the scale unit and the accumulator into the ORF, and post-processing then applies, e.g., a ReLU as a clamp.
Functions such as SiLU and GELU run there or on a \emph{vector processor}~\cite{ghodrati2024tandem,das2025hkn,das2026tessera}.
The floating-point modules use formats such as \ExMy{5}{4}, with 5 exponent and 4 mantissa bits; TF32 and BF16 are \ExMy{8}{10} and \ExMy{8}{7}.
The \emph{over-designed NPU} is this datapath without knobs.
In \qpu, a precision knob at each module input reduces the precision within each layer's datatype, in \emph{settings} from exact to most reduced.
A \emph{configuration} assigns a setting to every knob on every layer.
The quality loss $\dq$ of a configuration is the relative perplexity increase or absolute top-1 accuracy drop, in \%, from the exact mode.
The bound $B$ has the same unit as $\dq$; a 1\% bound is $B=1$.
\subsection{Motivational Study: Quality and Energy of Every Module}\label{sec:observations}

\begin{figure}[t]
  \centering
  \includegraphics[width=\columnwidth]{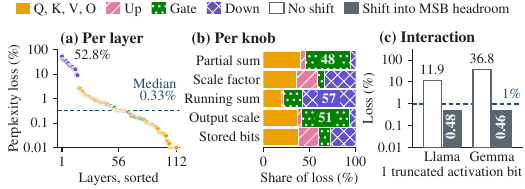}
  \caption{(a) Loss of two truncated activation bits per layer and (b) loss share per layer type and knob on Llama \wa{8}{8}; (c) one truncated bit on all layers.}
  \label{fig:sensitivity}
\end{figure}

To quantify how each module affects quality and energy, we characterize the case-study NPU (Section~\ref{sec:exp_setup}) on the workloads of Table~\ref{tab:workloads}.
An emulator reduces the precision of one module, on all layers or on one layer at a time, and measures the full-model loss. The energy model splits the energy by module.
O1 and O2 motivate a runtime-configurable precision in every module, and O3 shows why the settings are hard to select.

\textbf{O1: Every module's precision is a design choice that sets quality and energy, and the best choice differs by workload.}
Fig.~\ref{fig:choices} reduces the precision of one module beyond the MAC array at a time, from the over-designed precision (left).
Every reduced precision saves energy, but the workloads tolerate different precisions.
Six stored bits per activation keep ViT-B/16 within the 1\% bound but raise the perplexity of Gemma by \val{mc.c.m6.gemma}\% (Fig.~\ref{fig:choices}a).
Similarly, \ExMy{5}{4} partial sums exceed the bound on most workloads, whereas BF16 sums do not (Fig.~\ref{fig:choices}b).
\emph{The precision of each module must therefore be runtime-selectable.}

\textbf{O2: Configuring only the MAC array cannot reduce most of the energy (Fig.~\ref{fig:energy_reach}b).}
In the over-designed NPU, the MAC array consumes only \val{mod.mac.min}\% to \val{mod.mac.max}\% of the energy.
The load and store units, with their activation accesses to the on-chip memory, consume \val{mod.loadstore.min}\% to \val{mod.loadstore.max}\%, since every activation is read again for each tile of output channels.
\emph{Precision scaling must therefore cover every module.}

\textbf{O3: Sensitivity differs between layers and modules, and knobs interact (Fig.~\ref{fig:sensitivity}).}
Truncating two activation bits in one layer of Llama \wa{8}{8} raises the perplexity by \val{o2.max}\% for the most sensitive layer but by \val{o2.median}\% for the median one (Fig.~\ref{fig:sensitivity}a).
The most sensitive layers also differ between knobs (Fig.~\ref{fig:sensitivity}b).
One importance score per layer~\cite{dong2019hawq} thus misranks the layers for some knobs.
The knobs also interact.
A quantized group of activations often leaves its most significant bits unused, and we call these bits its \emph{headroom}.
If a knob first shifts the group into its headroom, truncating one activation bit raises the perplexity of Llama \wa{8}{8} by \val{o3.ls.on}\% instead of \val{o3.ls.off}\% (Fig.~\ref{fig:sensitivity}c).
The loss of a configuration thus differs from the sum of its settings' losses and must be measured on the full model.
The differences in sensitivity favor a setting per layer and module, but the configurations then grow exponentially with the layers, to more than $\smash{10^{\val{qt.space.exp}}}$ for Llama \wa{8}{8} (Table~\ref{tab:workloads}).
\emph{The settings of all modules must therefore be selected jointly from measured losses, per layer where this saves more energy.}

\begin{figure*}[t]
  \centering
  \includegraphics[width=\textwidth]{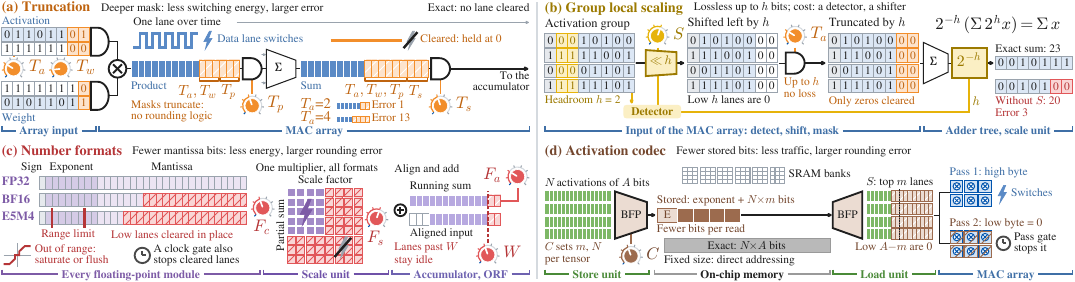}
  \caption{The precision-scaling mechanism of each knob group: (a) truncation, (b) group local scaling, (c) number formats, and (d) the activation codec.}
  \label{fig:knobs}
\end{figure*}
\section{Related Work}\label{sec:related}

Prior designs configure one module at a time, mostly the MAC array.
Bit-serial and bit-composable arrays~\cite{sharma2018bitfusion,lee2019unpu,ryu2019bitblade}, configurable-accuracy multipliers~\cite{mrazek2019alwann,elangovan2022axbxp}, DVAFS~\cite{moons2017dvafs}, design-time widths~\cite{reagen2016minerva}, and microscaling reduction trees~\cite{cuyckens2026mx} scale mainly the array~\cite{ibrahim2022taxonomy}.
X-NVDLA instead overscales compute and memory voltages~\cite{afzali2023xnvdla}.
After the array, A2Q constrains weights in training~\cite{colbert2023a2q}, PsumQuant and APSQ quantize partial sums~\cite{hwang2026psumquant,tan2025apsq}, and FIGNA bounds the alignment at design time~\cite{jang2024figna}.
For stored data, prior designs reduce storage precision~\cite{judd2016proteus}, compress zero values or bit planes~\cite{chen2017eyeriss,rhu2018cdma,cavigelli2019ebpc}, or detect the width of each group~\cite{lascorz2019shapeshifter}.
BFP designs set the mantissa width at design time~\cite{fowers2018brainwave}, in training~\cite{drumond2018hbfp,zhang2022fast}, at runtime in a compute-in-memory macro~\cite{chang2024bfpcim}, or per layer type for bit-serial units~\cite{fang2025anda}.
\emph{To our knowledge, none couples the stored width with a bit-parallel array or tunes it jointly with the other modules.}
To select the precision, vector processors~\cite{venkataramani2013qpvec} and transprecision units~\cite{mach2021fpnew} work per instruction, and mixed-precision quantization per layer~\cite{dong2019hawq,wang2019haq,yao2021hawqv3}.
Accuracy-aware tuners compose error profiles~\cite{sharif2021approxtuner} or tune one knob under statistical guarantees~\cite{mahajan2016mithra}. \qtune instead estimates each layer's share in the loss of each knob and certifies its selection.
\section{\qpu: Quality-Configurable Modules}\label{sec:qpu}

\qpu retains the full-precision modules of the over-designed NPU and makes their precision a runtime parameter.
This section addresses the first challenge, the cost of configurability, with three design rules and four knob groups (Figs.~\ref{fig:qpu_arch} and~\ref{fig:knobs}).

\subsection{Design Rules of a Quality-Configurable Module}\label{sec:principle}
First, the exact setting of a knob leaves its full-precision module unchanged, and the exact mode bypasses and gates off the knob circuitry.
Second, every reduced setting saves energy, by \emph{lane masking} except in the codec.
AND gates at the module input clear low-order \emph{bit lanes}, i.e., bit positions of a value, so that their registers and logic stop switching.
In the floating-point modules, a clock gate also stops a cleared lane's registers.
In the MAC array, however, a lane's clock net spans all rows, so a gate per lane would cost more than it saves. The array instead clock-gates idle multiplier passes (Section~\ref{sec:coupling}).
Third, the setting of a knob is a field of a configuration word per layer, which the load unit reads with the layer's operands and passes to the modules.
\emph{Software thus sets the precision of every module per layer at runtime, without re-synthesis or recompilation.}
A further technique that follows these rules needs only its circuitry and a field.

\subsection{MAC Array: Truncation and Group Local Scaling}\label{sec:mac}
Four \emph{truncation knobs} clear low-order lanes of the activation ($T_a$), the weight ($T_w$), the partial products ($T_p$), and the adder-tree outputs ($T_s$) (Fig.~\ref{fig:knobs}a).
\emph{Group local scaling} ($S$) reduces the truncation loss (O3).
A detector finds the headroom $h$ of each scaling group, i.e., of the activations that share a weight scale. A shifter then shifts the group left by $h$ bits before the masks.
After the adder tree, the scale unit subtracts $h$ from the exponent of the partial sum, which restores it exactly without a second shifter.
Since the $h$ lowest lanes of a shifted group are zero, truncating up to $h$ bits is lossless (Fig.~\ref{fig:knobs}b).

\subsection{Scale Unit, Accumulator, Post-Processing: Runtime Formats}\label{sec:postmac}
The floating-point modules receive format and width knobs, since their formats affect quality and energy (O1).
In the scale unit, $F_c$ sets the partial-sum format.
In the accumulator, $W$ sets the alignment width, i.e., the significand lanes that its shifter and adder keep, and $F_a$ the running-sum format in the ORF.
In post-processing, $F_o$ sets the output-scale format.
A narrower format holds a subset of the full-precision values, so the full-precision units serve every setting (Fig.~\ref{fig:knobs}c).
A setting clears low mantissa lanes in place, and range logic saturates or flushes values outside its exponent range.
The scale-factor format $F_s$ has no field; software rewrites the scale factors.

\subsection{Load and Store Units: Block Floating-Point Codec}\label{sec:codec}
The activation accesses to the on-chip memory consume a large energy share (O2), and a BFP codec reduces them.
For a group of $N$ activations of width $A$, a compressor in the store unit writes one shared exponent and $m$ bits per value, rounded with saturation.
An expander in the load unit restores the full width (Fig.~\ref{fig:knobs}d).
The codec knob $C$ selects $m$ and $N$ per stored tensor, for all layers that read it.

\subsection{Cross-Module Coupling of the Codec and the MAC Array}\label{sec:coupling}
\emph{Because the modules are designed together, a knob in one module can make a knob in another almost lossless.}
This coupling requires the codec group to be the scaling group of the MAC array.
The expander then restores each value, and local scaling shifts the $m$ stored bits of the group to the top lanes of the activation.
The low $A-m$ lanes are then zero in almost every group, so an activation truncation of this depth masks them with almost no loss.
If these lanes cover a whole multiplier pass, one clock gate per column, the \emph{pass gate}, stops the idle pass (Fig.~\ref{fig:knobs}d).
In effect, the integer MAC array computes such a layer in BFP, with a mantissa width that the codec selects at runtime. The array retains its exact mode without a second datapath.
Neither knob alone provides this saving. Truncation can discard significant bits, and the codec leaves the array at full width.

\section{\qtune: Deciding Knob Settings from Measurements}\label{sec:qtune}

\begin{algorithm}[t]
\caption{\qtune: deciding the knob settings under a bound}\label{alg:qtune}
\small
\begin{algorithmic}[1]
\Require model; knob settings, energies; bound $B$; disjoint sets $\setP$, $\setS$, $\setT$
\Ensure a configuration $\mathbf{c}$ certified on $\setT$: one setting per knob and layer
\State profile the magnitudes $\mu_{k,v}$ and shares $\sigma_{k,v,i}$ on $\setP$ \Comment{\ref{sec:profile}}
\State $\mathcal{M}\gets\{$near-lossless configuration$\}$ \Comment{measured on $\setS$}
\For{each allocation, share estimate, and coupling choice}
  \For{a fixed number of rounds, from $\beta=B$}
    \State $\mathbf{c}\gets$ greedy legal moves from $\mathbf{0}$ within $\beta$ \Comment{\ref{sec:alloc}}
    \State measure $\dqu(\mathbf{c})$ on $\setS$; add $\mathbf{c}$ to $\mathcal{M}$; $\beta\gets\beta\,B/\dqu$ \Comment{\ref{sec:loop}}
  \EndFor
\EndFor
\State $\mathcal{C}\gets$ best $\mathbf{c}\in\mathcal{M}$ with $\dqu\le b$, $b=B,\frac{3}{4}B,\frac{1}{2}B$; near-lossless $\mathbf{c}$
\State \Return the first $\mathbf{c}\in\mathcal{C}$ with $\dq_{\setT}+z_{\alpha/|\mathcal{C}|}\,s_{\setT}\le B$, else $\mathbf{0}$ \Comment{\ref{sec:cert}}
\end{algorithmic}
\end{algorithm}

\qtune addresses the second challenge: for a given model and bound $B$, it selects the setting of every knob on every layer (Algorithm~\ref{alg:qtune}).
A configuration $\mathbf{c}$ assigns a setting $v$ to every knob $k$ on every layer $i$, from the exact $v=0$ to the most reduced, and $\mathbf{0}$ is the exact configuration.
With $E(\mathbf{c})$ the energy of one inference, \qtune maximizes the saving $E(\mathbf{0})-E(\mathbf{c})$ subject to $\dq(\mathbf{c})\le B$.
\qtune treats every knob as a list of settings, each with an energy and a measured loss, so the same search covers a new knob.
Since measuring every configuration is infeasible (O3), \qtune predicts the loss from a profile (Section~\ref{sec:profile}) and allocates the bound by this prediction (Section~\ref{sec:alloc}).
Measurements then correct the prediction (Section~\ref{sec:loop}), and a final test certifies the selection (Section~\ref{sec:cert}).
The steps use a calibration set of two disjoint parts, $\setP$ and $\setS$, and a disjoint test set $\setT$, so the data that select a configuration never certify it.

\subsection{Separable Sensitivity Profiling}\label{sec:profile}
The profile separates the magnitude of a loss from the share of each layer in it.
The \emph{magnitude} $\mu_{k,v}$ is the loss on $\setP$ with setting $v$ of knob $k$ on every layer, so it includes accumulated errors.
The \emph{share} $\sigma_{k,v,i}$ of layer $i$ in this loss has two estimates.
The \emph{replay} estimate applies the setting to one layer at a time and takes the normalized error of the layer output.
The \emph{group} estimate measures one reference setting on each group of layers with the same role, e.g., one projection type, and divides the loss equally among its layers.
The group estimate ignores differences within a group (O3), which replay resolves from local errors alone, so \qtune searches with each.
The predicted loss is $\dqp_{k,v,i}=\mu_{k,v}\,\sigma_{k,v,i}$, and $\dqp(\mathbf{c})$ sums it over the layers and knobs of a configuration.
Interacting knobs, e.g., local scaling and truncation (O3), are profiled jointly as one compound knob.

\subsection{Energy-Aware Greedy Budget Allocation}\label{sec:alloc}
The allocator spends the bound in \emph{moves}, each raising one knob by one setting.
From $\mathbf{0}$, it repeatedly applies the legal move that saves the most energy per unit of predicted loss.
A move is legal if it saves energy and keeps the predicted loss within a budget $\beta$.
The \emph{uniform} allocation raises a knob on all layers and uses only the magnitudes, whereas the \emph{per-layer} allocation raises it on one layer and uses $\dqp_{k,v,i}$.
\qtune then also tries the coupling, truncating up to $A-m$ activation bits where the codec group is a scaling group.

\subsection{Measured Refinement and Statistical Acceptance}\label{sec:loop}
The additive prediction underestimates the loss when errors accumulate, so \qtune measures each allocated configuration, a \emph{proposal}, once on $\setS$.
The paired differences from the exact mode per image or token window yield the proposal's loss $\dq$ and standard error $s$.
A proposal is \emph{valid} if its one-sided 95\% upper confidence limit (UCL), $\dqu=\dq+1.645\,s$, is within~$B$. The factor 1.645 is the 95\% quantile of the standard normal distribution, which approximates the distribution of the mean loss over many windows or images.
\qtune first measures the \emph{near-lossless configuration}, with every knob at its most reduced setting without measured loss, as a candidate for every bound.
The budget $\beta$ starts at $B$ and is rescaled by $B/\dqu$ until a valid and an invalid proposal bracket the bound, and is then interpolated.
The valid proposal that saves the most energy is the \emph{selection} for $B$, or the exact mode if none saves energy.

\subsection{Certification on the Test Set}\label{sec:cert}
The UCL on $\setS$ covers each proposal, but not the selection among them.
Among many valid proposals, the one that saves the most tends to be one whose loss on $\setS$ is too low.
\qtune therefore retests the selection on $\setT$, following Learn then Test~\cite{angelopoulos2025ltt}.
Since the selection may fail on $\setT$, \qtune fixes fallbacks on $\setS$ beforehand: the selections for $3B/4$ and $B/2$ and the near-lossless configuration.
\qtune tests these $|\mathcal{C}|\le4$ candidates on $\setT$ in decreasing saving, each at level $\alpha/|\mathcal{C}|$ with $\alpha=5\%$ (Bonferroni).
\qpu deploys the first candidate with $\dq_{\setT}+z_{\alpha/|\mathcal{C}|}\,s_{\setT}\le B$, with $z$ the normal quantile, or the exact mode if none passes.
\emph{For data distributed like $\setT$, the expected loss of the deployed configuration then exceeds $B$ with probability at most $\alpha$.}
The guarantee assumes a normally distributed mean loss and independent samples; adjacent windows may be correlated.
\section{Experimental Setup}\label{sec:exp_setup}

We evaluate \qpu as a case study on a client NPU modeled on published ones~\cite{raha2021design,raha2025flexnpu,park2022samsungnpu}. This NPU has a digital compute-in-memory MAC array~\cite{chih2021dcim} of \val{hw.mac.weights} weights in \val{hw.mac.cols} columns and a \val{hw.mem.mib}~MiB on-chip SRAM.
The baseline is the over-designed NPU.

\begin{table}[t]
  \caption{Workloads and the quality of the exact mode}
  \label{tab:workloads}
  \centering
  \footnotesize
  \setlength{\tabcolsep}{1.8pt}
\begin{tabular}{@{}llllrrl@{}}
\toprule
 & & \multicolumn{2}{c}{Scale per} & NPU & Config. & Exact \\
\cmidrule(lr){3-4}
Model & Quant. & weight & activ. & layers & space & (FP32) \\
\midrule
\multicolumn{7}{@{}l}{\emph{WikiText-2 perplexity; loss: increase in \%}} \\
Llama-3.2-1B~\cite{meta2024llama32} & \wa{8}{8} & group & token & \val{wl.llama.layers} & $>\!10^{\val{qt.space.w8a8.exp}}$ & \val{wl.w8a8.ppl} (\val{wl.fp32.ppl}) \\
Llama-3.2-1B~\cite{meta2024llama32} & \wa{4}{16} & group & token & \val{wl.llama.layers} & $>\!10^{\val{qt.space.w4a16.exp}}$ & \val{wl.w4a16.ppl} (\val{wl.fp32.ppl}) \\
Gemma-4-E2B~\cite{gemma2026gemma4card} & \wa{8}{8} & group & token & \val{wl.gemma.layers} & $>\!10^{\val{qt.space.gemma.exp}}$ & \val{wl.gemma.ppl} (\val{wl.gemma.fp32}) \\
\midrule
\multicolumn{7}{@{}l}{\emph{ImageNet top-1 accuracy (\%); loss: absolute drop}} \\
ResNet-50~\cite{he2016resnet} & \wa{8}{8} & channel & tensor & \val{wl.rn50.layers} & $>\!10^{\val{qt.space.rn50.exp}}$ & \val{wl.rn50.top1} (\val{wl.rn50.fp32}) \\
ViT-B/16~\cite{dosovitskiy2021vit} & \wa{8}{8} & group & token & \val{wl.vit.layers} & $>\!10^{\val{qt.space.vit.exp}}$ & \val{wl.vit.top1} (\val{wl.vit.fp32}) \\
\bottomrule
\multicolumn{7}{@{}p{\columnwidth}@{}}{\rule{0pt}{2.4ex}\scriptsize Group: 32 input channels. Config.\ space: all knob settings on all layers. Exact: on $\setT$.} \\
\end{tabular}

\end{table}

\textbf{Workloads and quality.}
Table~\ref{tab:workloads} lists the workloads, quantized post-training; \wa{4}{16} follows deployed on-device models~\cite{qualcomm2025llama32card}.
The NPU runs the transformer blocks' linear layers and all vision-model layers; the vector processor runs the rest.
One \emph{inference} is one image or one \val{wl.window}-token window, as in prompt processing.
A bit-level emulator, checked against the RTL, measures WikiText-2 perplexity~\cite{merity2017pointer} or ImageNet top-1 accuracy~\cite{deng2009imagenet}.
For the language models, $\setP$ is the first \val{prof.llm.windows} WikiText-2 training windows and $\setS$ the first \val{cal.llm.windows} validation windows. The test set $\setT$ holds all remaining validation windows, \val{cert.w8a8.windows} for Llama and \val{cert.gemma.windows} for Gemma, whose tokenization yields more windows.
For the vision models, $\setP$ and $\setS$ take disjoint fifths of the ImageNet validation images, \val{cal.rn50.images} each, and $\setT$ the remaining \val{cert.cv.images}.
Each search of \qtune measures at most \val{qt.passes} proposals on $\setS$ per bound, $B=0.5$, 1, 2.5, or 5.

\textbf{Energy model.}
Every module is synthesized at full width and with the lanes of representative settings removed. We use Synopsys Design Compiler and the ASAP7 7~nm process design kit~\cite{clark2016asap7} (TT, 0.7~V, 1~GHz).
Without annotated switching activity, we assume a register's data power is \val{em.act} times its clock power, which gate-level simulation checks (Section~\ref{sec:limits}).
Masked lanes of the MAC array still draw clock power; idle passes and modules are clock-gated in \qpu and the baseline.
Layer energy follows from the compiler schedule and, for the memory, from CACTI~\cite{balasubramonian2017cacti} at 22~nm scaled to 7~nm.
In both designs, the store unit combines outputs into full memory rows, so compressed stores write fewer rows, and 4-bit weights move packed, two per byte.
The \emph{datapath energy} covers all modules and the on-chip memory for the layers that the NPU runs in one inference, but not the vector processor (Section~\ref{sec:system}) or off-chip memory.

\textbf{Compared designs.}
\emph{MAC-only} configures only the MAC array, as existing NPUs do, with \qpu's MAC-array knobs set per layer.
\emph{Per-model} sets each knob of \qpu once per model, i.e., to the same setting on every layer.
Two static designs instead fix each knob of \qpu at one setting at design time.
Each therefore omits the knob circuitry and the lanes that its settings clear, an advantage over \qpu.
\emph{Static} is one such NPU for all four \wa{8}{8} workloads, so its settings must pass the bound on each workload.
\emph{Static per model} builds one such NPU, called a \emph{chip}, for each workload, at the per-model configuration that saves the most within the bound.
For \wa{4}{16}, \emph{Datatype} stores each tensor's activations in 16 bits or rounded to 8 bits, and \emph{BFP-8} stores all activations in 8-bit BFP.
\qtune selects and certifies every design's configuration as for \qpu.
Per-model and Static per model may also select Static's configurations.

\textbf{Robustness tests.}
The certification covers only data distributed like $\setT$, so we also test the certified configurations on shifted inputs, i.e., \val{cal.llm.windows} LAMBADA windows~\cite{paperno2016lambada} and ImageNet-V2~\cite{recht2019imagenetv2}, by $\dq$.
We test them on updated models, i.e., Llama-3.2-1B-Instruct~\cite{meta2024llama32}, the V1 weights of ResNet-50, and DeiT-B~\cite{touvron2021deit} for ViT-B/16, by the UCL.
If a configuration exceeds the bound in the developer's validation, the deployment software writes a validated tighter one. On shifted inputs, this is a passing one certified for a tighter bound, and on an updated model, the passing one measured there that saves the most.
\section{Results and Discussion}\label{sec:results}

\begin{figure*}[t]
  \centering
  \includegraphics[width=\textwidth]{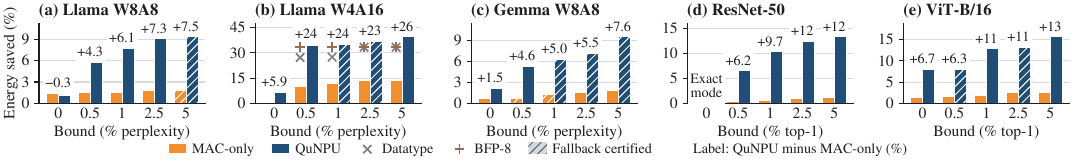}
  \caption{Energy saved by \qpu, MAC-only, and the static datatypes of \wa{4}{16} within each bound; labels: \qpu's saving minus MAC-only's, in \%.}
  \label{fig:bounds}
\end{figure*}

\begin{figure*}[t]
  \centering
  \includegraphics[width=\textwidth]{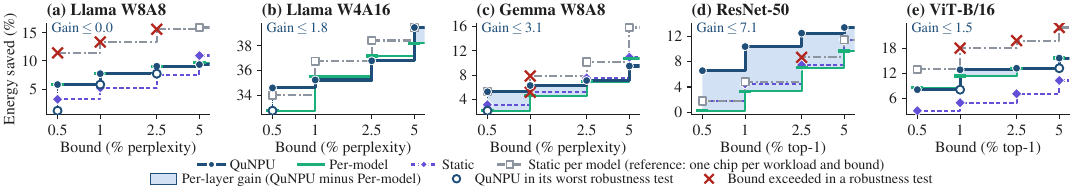}
  \caption{Energy saved within each bound by \qpu, Per-model, Static, and Static per model, a reference chip per workload and bound.}
  \label{fig:designs}
\end{figure*}

We first show that \qpu's knobs cost little and that \qtune selects and certifies their settings. We then show that configuring every module saves more energy than configuring only the MAC array, and finally compare \qpu with per-model and static designs.

\subsection{Implementation: Area, Timing, and Exact-Mode Energy}\label{sec:hwcost}

\begin{table}[t]
  \caption{Knob circuitry per module: area, energy cost, and energy saved}
  \label{tab:hw}
  \centering
  \footnotesize
  \setlength{\tabcolsep}{2.5pt}
\begin{tabular}{@{}l@{\hspace{4pt}}l@{\hspace{4pt}}lrrrr@{}}
\toprule
Module & Knobs & Circuitry & \multicolumn{2}{c}{Area} & \multicolumn{2}{c}{Energy (\%)} \\
\cmidrule(lr){4-5}\cmidrule(lr){6-7}
 & & & \textmu m$^2$ & \% & cost & saved \\
\midrule
MAC array & \textcolor{ktrunc}{$T_{a,w,p,s}$} & \textcolor{gray}{\scriptsize masks} & 1,587 & 0.6 & $<$0.1 & 0.0--13.7 \\
 & \textcolor{kscale}{$S$} & \textcolor{gray}{\scriptsize shifters} & & & & \\
Scale unit & \textcolor{kformat}{$F_c$}, \textcolor{kformat}{$F_s$} & \textcolor{gray}{\scriptsize masks, range logic} & 608 & 0.2 & $<$0.1 & 0.0--1.8 \\
Accumulator & \textcolor{kformat}{$W$}, \textcolor{kformat}{$F_a$} & \textcolor{gray}{\scriptsize masks, range logic} & 1,333 & 0.5 & $<$0.1 & 0.5--1.5 \\
Post-processing & \textcolor{kformat}{$F_o$} & \textcolor{gray}{\scriptsize masks, range logic} & 342 & 0.1 & $<$0.1 & $<$0.1 \\
Load/store units & \textcolor{kcodec}{$C$} & \textcolor{gray}{\scriptsize BFP codec} & 5,400 & 2.2 & 1.0--1.3 & 3.6--21.9 \\
Clock gates & all & \textcolor{gray}{\scriptsize \val{hw.gate.cells} cells} & 172 & $<$0.1 & 0.1 & \\
\midrule
Total & & & 9,442 & \val{hw.area.all.pct} & 1.2--1.5 & 6.3--35.2 \\
\bottomrule
\multicolumn{7}{@{}p{\columnwidth}@{}}{\rule{0pt}{2.4ex}\scriptsize Area, energy: \% of the over-designed NPU's datapath; ranges over the workloads.} \\
\end{tabular}

\end{table}

Table~\ref{tab:hw} lists each module's knob circuitry with its area, energy cost, and the saving lost at the 1\% bound when only this module returns to exact.
The circuitry adds \val{hw.area.all.pct}\% to the datapath logic area, every module meets 1~GHz in synthesis, and the schedules are unchanged.
In the exact mode, the circuitry is gated off. While any knob is set, it costs \val{att.overhead.min}\% to \val{att.overhead.max}\% of the datapath energy, and all savings are net of this cost.
\emph{Configurability thus costs little area, little exact-mode energy, and no cycles, so \qpu's design rules meet the first challenge.}

\textbf{Post-layout validation.}\label{sec:limits}
An open-source flow~\cite{ajayi2019openroad} placed and routed one MAC-array column with its clock tree, which we simulated on recorded operands.
With the column's ratio of data to clock power, \qpu's 1\%-bound saving changes by at most \val{routed.delta.abs}\% of the datapath energy, and its lead over MAC-only shrinks but remains on every workload.
The column also confirms the choice to mask the MAC array's lanes without per-lane clock gates, which would raise its exact-mode power.

\subsection{Configurations Selected by \qtune and Ablations}\label{sec:configs}

\begin{table}[t]
  \caption{Knob settings for the 1\% bound, energy saved, and tuning cost}
  \label{tab:config}
  \centering
  \footnotesize
  \setlength{\tabcolsep}{1.6pt}
\begin{tabular}{@{}lccccc@{}}
\toprule
\shortstack[l]{Knob\\\textcolor{gray}{\scriptsize gray: \% of layers}} & \shortstack{Llama\\\wa{8}{8}} & \shortstack{Llama\\\wa{4}{16}} & \shortstack{Gemma\\\wa{8}{8}} & \shortstack{ResNet-50\\\mbox{}} & \shortstack{ViT-B/16\\\mbox{}} \\
\midrule
\textcolor{ktrunc}{$T_a$} activation & -- & 8 & -- & -- & 1--3 \\
\textcolor{ktrunc}{$T_w$} weight & 1 & -- & -- & -- & -- \\
\textcolor{ktrunc}{$T_p$} product & 2 & -- & 1 & -- & 2\textsuperscript{\textcolor{gray}{68}} \\
\textcolor{ktrunc}{$T_s$} sum & 4 & -- & 2\textsuperscript{\textcolor{gray}{3}} & -- & 4 \\
\textcolor{kscale}{$S$} local scaling & on & on & on & -- & on \\
\textcolor{kformat}{$F_c$} partial sum & BF16 & -- & E5M4--TF32 & BF16\textsuperscript{\textcolor{gray}{98}} & BF16 \\
\textcolor{kformat}{$F_s$} scale factor & -- & -- & -- & E5M4 & E5M2/E5M4 \\
\textcolor{kformat}{$W$} alignment & 8 & 10 & 8 & -- & 8\textsuperscript{\textcolor{gray}{98}} \\
\textcolor{kformat}{$F_a$} running sum & TF32 & -- & TF32 & BF16/TF32 & BF16/TF32 \\
\textcolor{kformat}{$F_o$} output scale & FP16 & -- & -- & BF16\textsuperscript{\textcolor{gray}{77}} & BF16 \\
\textcolor{kcodec}{$C$} width $m$ & 6 & 7 & 5--7\textsuperscript{\textcolor{gray}{76}} & 4--7\textsuperscript{\textcolor{gray}{98}} & 3--6\textsuperscript{\textcolor{gray}{98}} \\
\textcolor{kcodec}{$C$} group $N$ & 8 & 32 & 8 & 8/32 & 8/32 \\
\midrule
energy saved (\%) & 7.7 & 35.2 & 6.3 & 10.4 & 12.8 \\
load/store alone & 3.1 & 20.8 & 1.2 & 4.1 & 7.9 \\
\midrule
saved at $B\!=\!0.5$ & 5.8 & 34.6 & 5.3 & 6.6 & 8.0 \\
near-lossless & 1.1 & 6.6 & 2.2 & 0.0 & 8.0 \\
\midrule
\qtune evaluations & 178 & 165 & 193 & 144 & 166 \\
\bottomrule
\multicolumn{6}{@{}p{\columnwidth}@{}}{\rule{0pt}{2.4ex}\scriptsize --: exact; a--b, a/b: set per layer. Saved: \% of the over-designed NPU's datapath energy.} \\
\end{tabular}

\end{table}

\begin{table}[t]
  \caption{Energy saved by \qtune and its ablations}
  \label{tab:ablation}
  \centering
  \footnotesize
  \setlength{\tabcolsep}{1.9pt}
\begin{tabular}{@{}lccccccc@{}}
\toprule
Method & \shortstack{Llama\\\wa{8}{8}} & \shortstack{Llama\\\wa{4}{16}} & \shortstack{Gemma\\\wa{8}{8}} & \shortstack{ResNet-50\\\mbox{}} & \shortstack{ViT-B/16\\\mbox{}} & \shortstack{Mean\\$B\!>\!0$} & \shortstack{Cases\\$<$/$=$/$>$} \\
\midrule
Random search & 0.0$^\ddagger$ & 0.5 & 0.0$^\ddagger$ & 0.0$^\ddagger$ & 0.6 & 0.5 & 20/0/0 \\
Uniform only & 7.7 & 35.5 & 4.7$^\dagger$ & 2.4 & 11.3$^\dagger$ & 13.3 & 10/7/3 \\
Single score & 7.7 & 35.2$^\dagger$ & 5.6$^\dagger$ & 7.4 & 11.6$^\dagger$ & 14.2 & 10/6/4 \\
No interaction & 6.7 & 35.8 & 5.2$^\dagger$ & 10.4 & 11.9$^\dagger$ & 14.3 & 12/4/4 \\
No replay & 7.7 & 35.2$^\dagger$ & 5.9$^\dagger$ & 10.4 & 11.6$^\dagger$ & 14.9 & 2/17/1 \\
\midrule
\textbf{\qtune (full)} & \textbf{7.7} & \textbf{35.2$^\dagger$} & \textbf{6.3$^\dagger$} & \textbf{10.4} & \textbf{12.8} & \textbf{14.9} & -- \\
\bottomrule
\multicolumn{8}{@{}p{\columnwidth}@{}}{\rule{0pt}{2.4ex}\scriptsize Saved at the 1\% bound, \% of the over-designed NPU's datapath energy; $^\dagger$: a fallback passed; $^\ddagger$: none passed (exact mode); $=$: within 0.05\%.} \\
\end{tabular}

\end{table}

Table~\ref{tab:config} lists the certified settings for the 1\% bound: cleared lanes for truncation, retained lanes for $W$, and the codec's $m$ and $N$.
No two models receive the same settings, and several knobs are set on only some layers (O1, O3).
\emph{This variation justifies \qpu's runtime knobs, set per layer, since no design-time setting suits every model.}
\qtune tuned and certified each model once for all bounds, with \val{qt.meas.min} to \val{qt.meas.max} full-model evaluations on $\setP$, $\setS$, and $\setT$. An exhaustive search is infeasible (Table~\ref{tab:workloads}).
On $\setT$, the selection on $\setS$ passes in \val{cert.qpu.sel} of \val{cert.qpu.n} workload-bound cases, and in the other \val{cert.qpu.other}, a fallback passes and saves less (hatched in Fig.~\ref{fig:bounds}).
\emph{\qtune thus meets the second challenge with a practical number of measurements, and its fallbacks yield a certified configuration in every case.}

\textbf{Ablations.} Table~\ref{tab:ablation} compares \qtune with five variants, each selected on $\setS$ and certified on $\setT$, and counts the cases in which a variant saves less, as much, or more.
\emph{Random search} sets random knobs on random layers without a loss estimate, in as many configurations as \qtune measures. It saves less in all \val{qta.n} cases.
\emph{Uniform only} omits the per-layer allocation, \emph{Single score} uses one importance score per layer for all knobs, and \emph{No interaction} profiles the truncation knobs without local scaling.
These variants save less in \val{qta.uniform.lo}, \val{qta.single.lo}, and \val{qta.noint.lo} cases, respectively, whereas \emph{No replay}, with only the group shares, saves about as much.
A variant saves more mostly where \qtune deploys a fallback.
\emph{\qtune's profiled loss estimate thus provides most of the saving, and its per-layer allocation, interaction profile, and, on ResNet-50, per-knob scores add to it.}

\subsection{Energy Savings Across Quality Bounds: \qpu versus MAC-Only}\label{sec:main_result}

Fig.~\ref{fig:bounds} plots the energy that \qpu and MAC-only save near-losslessly (0) and within bounds up to 5\%.
\qpu saves \val{save.min.qpu.0.5}\% to \val{save.max.qpu.0.5}\% at the 0.5\% bound and \val{save.min.qpu.1}\% to \val{save.max.qpu.1}\% at the 1\% bound (Table~\ref{tab:config}).
Even near-losslessly, \qpu saves \val{floor.min.qpu.red}\% to \val{floor.max.qpu.red}\% on every workload except ResNet-50.
At bounds of 0.5\% to 5\%, \qpu saves \val{gain.min.mac.all}\% to \val{gain.max.mac.all}\% more than MAC-only (labels in Fig.~\ref{fig:bounds}), because the modules outside the array provide most of the saving (O2).
Near-losslessly on Llama \wa{8}{8}, however, MAC-only saves more, as \qpu's knob circuitry costs more there than its knobs outside the array save.
The load and store units contribute the most, since their codec reduces the activation accesses to the on-chip memory (Table~\ref{tab:hw}).
However, set alone on every layer within the 1\% bound on $\setS$, they save \val{hol.gain.min}\% to \val{hol.gain.max}\% less than \qpu with all modules (O1, Table~\ref{tab:config}).
The MAC array saves much only on \wa{4}{16}, where the coupling makes truncating eight activation bits almost lossless (Table~\ref{tab:config}).
On \wa{4}{16}, static 8-bit activations give most of \qpu's saving (BFP-8: \val{save.w4a16.bfp8.1}\%), but Datatype and BFP-8 save less at every bound.
\emph{These results justify \qpu's holistic design, with knobs in every module, set jointly, in fine steps, and coupled across modules.}

\subsection{Runtime Configuration versus Per-Model and Static Designs}\label{sec:static}

\begin{figure}[t]
  \centering
  \includegraphics[width=\columnwidth]{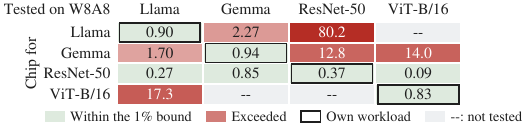}
  \caption{Loss (UCL, \%) of each Static-per-model chip for the 1\% bound.}
  \label{fig:risk}
\end{figure}

\textbf{Per-layer settings add most on ResNet-50.}
Since layers differ in sensitivity (O3), \qpu saves more than Per-model (Fig.~\ref{fig:designs}) in \val{permodel.below.n} of \val{permodel.n} cases, including every bound on ResNet-50 (shaded).
\emph{The largest gain is \val{grid.gain.max}\%, on ResNet-50 at the 1\% bound.}
There, \qpu stores activations with 4 to 7 bits per value (Table~\ref{tab:config}), whereas a uniform setting must suit the most sensitive layer.
Per-model saves more only where \qpu deploys a fallback (hatched in Fig.~\ref{fig:bounds}).
\emph{The configuration word per layer and \qtune's per-layer allocation thus pay off where layers differ in sensitivity.}

\textbf{One static design saves less in most cases.}
Static must pass the bound on all four \wa{8}{8} workloads, so every module must suit the least tolerant workload and layer.
Static saves less than \qpu in \val{static.wins} of \val{static.pairs} cases; in the others, \qpu deploys a fallback.
\emph{For an NPU that runs several models, \qpu's runtime knobs thus save more than one fixed precision in most cases.}

\textbf{A chip per workload is a reference.}
Static per model saves more than \qpu on its own workload in \val{chip.own.more} of \val{chip.own.n} cases and about as much in \val{chip.own.eq}.
Its lead stems mainly from \qpu's knob circuitry and the clock power of the masked lanes, which the chip omits.
However, \qpu saves more on ResNet-50 at every bound and on \wa{4}{16} at the 0.5\% bound, because the chip, like Per-model, has one setting per knob.
Moreover, a chip for the 1\% bound exceeds the bound in \val{cross.over} of \val{cross.n} tests on the other \wa{8}{8} workloads whose profiles include the chip's settings. The largest loss is \val{cross.worst}\% (Fig.~\ref{fig:risk}).
\emph{Since one NPU must run every model, the chip's lead on its own workload is the price of \qpu's runtime configurability.}

\textbf{A static design cannot move to a tighter configuration.}
On shifted inputs or updated models, \qpu's certified configurations exceed the bound in \val{rob.qpu.over} of \val{rob.cases} cases. Static per model exceeds it in \val{rob.chip.over} of \val{rob.chip.n}, and Static only on Gemma at the 1\% bound (crosses in Fig.~\ref{fig:designs}).
\qpu then moves to a tighter configuration that passes the same robustness test and saves less (open circles).
A chip can neither change its configuration nor compute exactly, so it needs a margin.
A chip for a tighter bound passes our tests on the \wa{8}{8} transformers. Except on Gemma at the 1\% bound, it still saves more than \qpu in its worst test, but the margin is known only after the change.
\emph{Runtime configurability thus lets a single \qpu serve every workload and tighten its configuration, unlike any static design.}

\textbf{System level.}\label{sec:system}
If the NPU runs a whole model, CPU and GPU idle, so \qpu's saving is also the SoC's.
Including an assumed vector-processor power, \qpu's 1\%-bound saving is \val{save.min.qpu.chip1}\% to \val{save.max.qpu.chip1}\%.
\emph{\qpu thus lowers the energy per inference, which sets battery life.}
\section{Conclusion}\label{sec:conclusion}

NPUs configure mainly the MAC array, but the other modules, including their on-chip memory accesses, consume more energy than the array and determine the quality.
We proposed \qpu, whose design rules make every module quality-configurable at runtime at low cost. Our tuner, \qtune, selects per-layer settings that save the most energy within the bound.
In the case study, configuring all modules jointly saves energy within a 0.5\% bound, more than the MAC array alone and, in most cases, one static design.
A chip per model usually saves more on its own model, but most such chips exceed the bound on other models, and none can tighten its configuration.
Further techniques can be added to \qpu as knobs.

\IEEEtriggeratref{65}
\bibliographystyle{IEEEtran}
\bibliography{main}

\end{document}